\documentclass[reprint,superscriptaddress,amsmath,amssymb,aps,prl,longbibliography]{revtex4-2}

\usepackage{graphicx,tabularx,makecell}
\usepackage{amsmath,amsfonts,amssymb}
\usepackage{mathtools}
\usepackage{bm,dsfont}
\usepackage[dvipsnames]{xcolor}
\usepackage[bookmarks=true,colorlinks=true,urlcolor=blue,linkcolor=blue,citecolor=blue,breaklinks]{hyperref}
\usepackage[all]{hypcap}
\usepackage{xspace}
\usepackage{ulem}

\graphicspath{{figs/}}

\renewcommand{\arraystretch}{1.3}
\definecolor{pu}{RGB}{200,50,200}
\definecolor{gr}{RGB}{0,187,0}
\definecolor{bl}{RGB}{68,34,200}
\definecolor{re}{RGB}{200,34,68}
\definecolor{ye}{RGB}{255,165,0}
\definecolor{oran}{RGB}{255,170,0}

\newcommand{\RNum}[1]{\uppercase\expandafter{\romannumeral #1\relax}}

\begin{document}

\title{Entropy-driven crossovers in topological systems}

\author{Liangtao Peng}
\thanks{These authors have contributed equally to this work.}
\affiliation{Department of Physics, Washington University in St. Louis, St. Louis, Missouri 63130, USA}

\author{Songyang Pu}
\thanks{These authors have contributed equally to this work.}
\affiliation{Department of Physics, Washington University in St. Louis, St. Louis, Missouri 63130, USA}

\author{Yuval Oreg}
\affiliation{Department of Condensed Matter Physics, Weizmann Institute of Science, Rehovot, Israel 7610001}

\author{Shaffique Adam}
\affiliation{Department of Physics, Washington University in St. Louis, St. Louis, Missouri 63130, USA}


\date{\today}

\begin{abstract}
Recent experiments [\href{https://www.nature.com/articles/s41586-024-08470-1}{Nature \textbf{637}, 1090 (2025)}; \href{https://arxiv.org/abs/2607.08710}{arXiv:2607.08710 (2026)}] on rhombohedral graphene reveal an unusual temperature dependence of the Hall conductance. At filling $\nu=2/3$, it evolves from near $e^2/h$ toward $2e^2/(3h)$ upon heating. We propose that the entropy of low-energy excitations favors a fractional Chern insulator over a competing charge-ordered state. Using exact diagonalization and the Kubo formula, we reproduce this trend in a phenomenological model of rhombohedral graphene. In a triangular-lattice model, the Hall conductance rises from zero toward the same fractional value. By combining free energies obtained from the many-body spectrum with Hall conductance calculated using the Kubo formula, we introduce a new framework for using exact diagonalization to identify entropy-driven crossovers at finite temperature and explore their possible connection to thermodynamic phase transitions.

\end{abstract}

\maketitle

\begin{figure}[t]
 \centering
 \includegraphics[trim={0.1cm 0.2cm 0.2cm 0.2cm},clip,width=\linewidth]{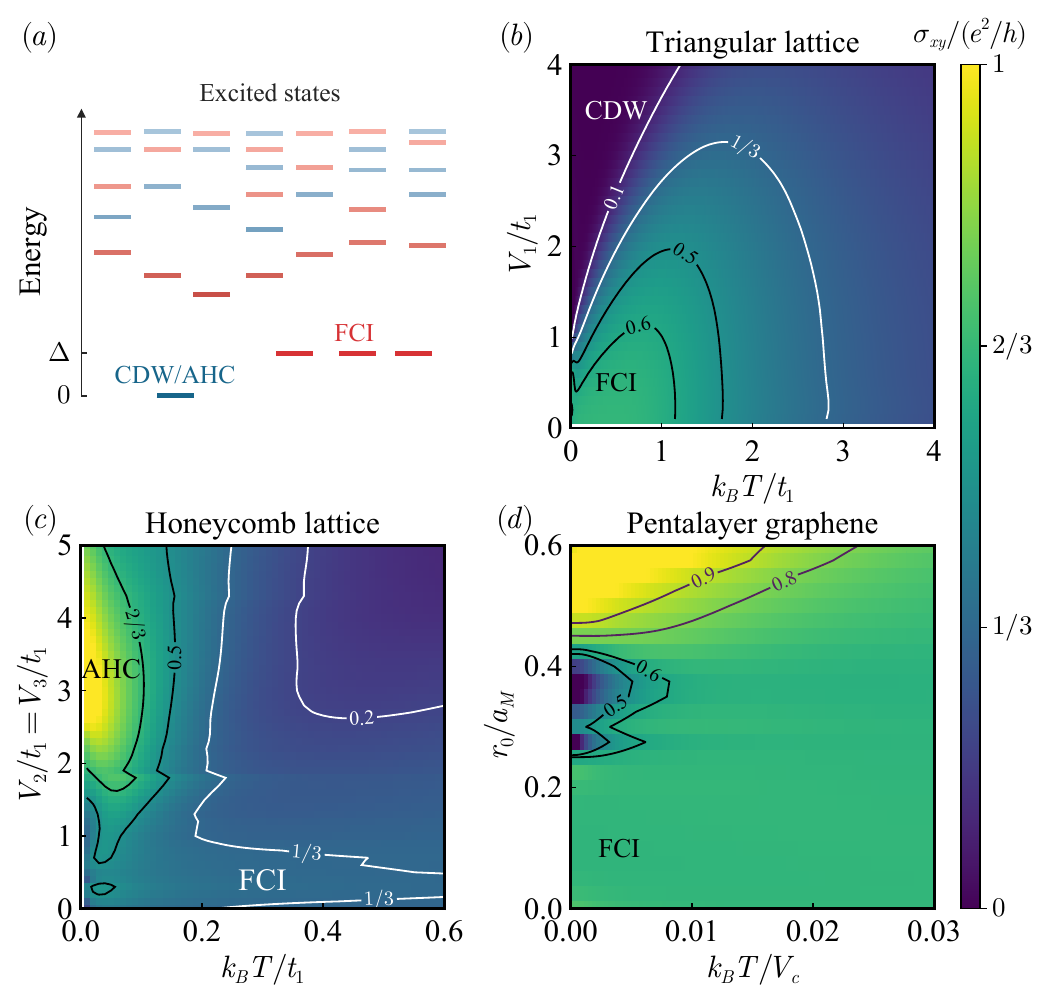}
 \caption{Proposed entropy-driven competition between topologically distinct states. (a) Schematic many-body spectrum with an excited fractional Chern insulator manifold separated by an energy $\Delta$ from a charge-density wave or anomalous Hall crystal ground state. (b) Finite-temperature Hall conductivity $\sigma_{xy}$ for a triangular lattice with competing FCI and CDW states at $\nu=2/3$, (c) for a generalized Haldane model with competing FCI and AHC states at $\nu=1/3$ along $V_2=V_3$, and (d) for rhombohedral pentalayer graphene. Here $V_c=e^2/(4\pi\epsilon_0\kappa a_M)$ is the characteristic Coulomb energy.}
 \label{fig:overview}
 \vspace{-0.2in}
\end{figure}

\textit{Introduction.---}An important goal of modern condensed matter physics is to realize and control many-body phases with distinct symmetries and topological responses by tuning the interplay between electronic band structure and Coulomb interactions. Rhombohedral pentalayer graphene nearly aligned with hexagonal boron nitride (hBN) has emerged as a versatile platform for this purpose. Dual gates independently control the carrier density and perpendicular electric displacement field, allowing continuous tuning of band filling, layer polarization, and the effective moir\'e potential experienced by the electrons \cite{AronsonPRX2025Displacement}. The relative graphene–hBN twist angle provides an additional design parameter that controls the moir\'e period and the stability of correlated topological states \cite{Li2025Stackingorientation}. Experiments have revealed integer and fractional quantum anomalous Hall states, together with signatures of a composite Fermi liquid at half filling \cite{LuN2024Fractional}. Further experiments have expanded this landscape, identifying competing topologically trivial and nontrivial charge density waves, as well as extended quantum anomalous Hall states exhibiting integer Hall quantization over a broad range of fillings \cite{AronsonPRX2025Displacement,LuN2025Extended}. Beyond the moir\'e regime, rhombohedral pentalayer graphene also hosts unconventional superconductivity, with experimental signatures suggestive of chiral pairing \cite{HanN2025Signatures}.

While many-body phases at zero temperature are characterized by their ground states, finite-temperature behavior is governed by the thermal population of excited states. Recent experiments on rhombohedral graphene reveal an unusual temperature evolution at filling $\nu \simeq 2/3$: at low temperatures, the Hall conductance $\sigma_{xy} \simeq e^2/h$ and quasiparticle charge $e^* \simeq e$ are consistent with a generalized anomalous Hall crystal (AHC), while increasing temperature drives $\sigma_{xy}$ toward $2e^2/(3h)$, characteristic of a fractional Chern insulator (FCI)~\cite{Li2026Competing}. These observations raise a fundamental question about how temperature shapes competition between these phases.

One possible mechanism is entropic stabilization, in which a phase with a higher ground-state energy can become thermodynamically favored upon heating if its larger entropy compensates for the energy cost in the free energy, $F=U-TS$. Such competition was explored in early studies of transitions between Laughlin liquids and Wigner crystals~\cite{PlatzmanPRL1993Quantum} and has recently been invoked to explain the thermal evolution of rhombohedral graphene, where the entropy may arise from low-energy bulk collective modes~\cite{Kim2026Entropydriven,PatriPRB2024Extended} or edge excitations~\cite{ShavitPRB2024Entropyenhanced,WeiPRB2025Edgedriven}. Disorder and impurity effects offer another explanation~\cite{DasSarmaPRB2024Thermal,HuangPRB2026Impurityinduced}.  The central challenge is to identify the excitations responsible for the entropy difference between competing phases and quantitatively connect their contributions to the observed Hall response.  This requires a microscopic treatment that captures the competing correlated phases, their excitation spectra, and their finite-temperature transport within a common framework.  

In this Letter, we use exact diagonalization (ED) to study three microscopic models, including one for rhombohedral pentalayer graphene on hBN. We use the excited states obtained by ED to study how competition between phases at zero temperature shapes transport upon heating. Comparing the free energy with the Hall response lets us identify a crossover on a finite cluster without assigning each excited state to a phase. Interestingly, for the pentalayer model, in an appropriate parameter regime, the Hall conductance decreases from approximately $e^2/h$ at zero temperature towards $2e^2/(3h)$ at finite temperature, in qualitative agreement with experiment.

Figure~\ref{fig:overview} summarizes our main results. We consider three microscopic models in which charge-ordered and FCI states compete at zero temperature. Near the phase boundary, a charge density wave (CDW) or AHC can have a lower ground-state energy than the FCI. Remarkably, heating can drive the Hall conductance toward the fractional value from either side.  In the triangular-lattice model at $\nu=2/3$ [Fig.~\ref{fig:overview}(b)], the Hall conductance increases from zero toward $2e^2/(3h)$, while in the honeycomb-lattice model at $\nu=1/3$ [Fig.~\ref{fig:overview}(c)] and pentalayer graphene at $\nu=2/3$ [Fig.~\ref{fig:overview}(d)], it decreases from $e^2/h$ toward $e^2/(3h)$ and $2e^2/(3h)$, respectively. 


\textit{Our Approach and Method.---}  If the many-body spectrum admits a partition into charge-ordered ($\mathrm C$) and FCI ($\mathrm F$) ensembles as illustrated in Fig.~\ref{fig:overview}(a) then $Z\simeq Z_{\mathrm C}+Z_{\mathrm F}$, and their relative thermal weights satisfy 
\begin{equation}
\frac{Z_{\mathrm F}}{Z_{\mathrm C}}
=\exp\!\left[-\beta(F_{\mathrm F}-F_{\mathrm C})\right],
\quad
Z_\alpha=\sum_{n\in\alpha}e^{-\beta E_n},
\label{eq:relative_partition_functions}
\end{equation}
where $\beta=(k_{\mathrm B}T)^{-1}$ and $F_\alpha=-k_{\mathrm B}T\ln Z_\alpha=U_\alpha-TS_\alpha$.  Close to the ground-state phase boundary, it is possible that the charge ordered phase has lower energy than the FCI, but an entropy advantage at finite temperature can drive a phase transition.  We can classify the low-energy manifolds into (C) or (F) by calculating the many-body Chern number and static structure factor (see SM~\cite{Note1}).  However, this classification becomes ambiguous in the dense spectrum of higher excited states.  Instead, we probe this competition through the Hall conductance, which we calculate by ED at boundary twists $\bm{\theta}=(\theta_x,\theta_y)\in[0,2\pi)^2$~\cite{NiuPRB1985Quantized, OnishiPRX2024Fundamental,BashanPRL2022DegeneracyProjected}. The twist-averaged Kubo formula reads
\begin{align}
\frac{\sigma_{xy}(T)}{e^2/h}
&=\int\frac{d^2\theta}{2\pi}
  \sum_n \frac{e^{-\beta E_n}}{Z}\,\mathcal K_n,
\label{eq:thermal_hall_conductivity_simplified}\\
\mathcal K_n
&=-2\sum_{m\ne n}
  \frac{\operatorname{Im}\!\left[
  \langle n|H_x|m\rangle\langle m|H_y|n\rangle\right]}
  {(E_n-E_m)^2+\eta^2}.
\notag
\end{align}
Here $Z=\sum_n e^{-\beta E_n}$, $\beta=(k_{\mathrm B}T)^{-1}$, $H_\mu=\partial H/\partial\theta_\mu$, and $\eta>0$ is an energy regulator. All quantities are evaluated at the same twist. 

When the relative weights $Z_\alpha/Z$ depend weakly on twist~\cite{KudoPRL2019ManyBody, PuPRB2021Composite}, grouping the sum gives
\begin{equation}
\sigma_{xy}(T)\simeq
\frac{Z_{\mathrm C}\sigma_{\mathrm C}(T)
     +Z_{\mathrm F}\sigma_{\mathrm F}(T)}
     {Z_{\mathrm C}+Z_{\mathrm F}}.
\label{eq:sigma}
\end{equation}
Here $\sigma_\alpha(T)$ is the same as Eq.~\ref{eq:thermal_hall_conductivity_simplified} but with normalized weights $e^{-\beta E_n}/Z_\alpha$ for $n\in\alpha$ while retaining all the virtual intermediate states in $\mathcal K_n$. The Hall conductance can thus approach $2e^2/(3h)$ at temperatures high enough for the FCI ensemble to dominate the partition function ($Z_{\mathrm F}\gg Z_{\mathrm C}$), yet low enough that thermal corrections to $\sigma_{\mathrm F}(T)$ remain small. The advantage of this approach is that ED gives both the thermal weights and the current matrix elements. We can thus follow the Hall crossover directly from the Kubo formula without assuming which excitations dominate the entropy.

\begin{figure*}[t]
 \centering
 \includegraphics[trim={0.2cm 0.1cm 0.2cm 0.2cm},clip,width=0.9\textwidth]{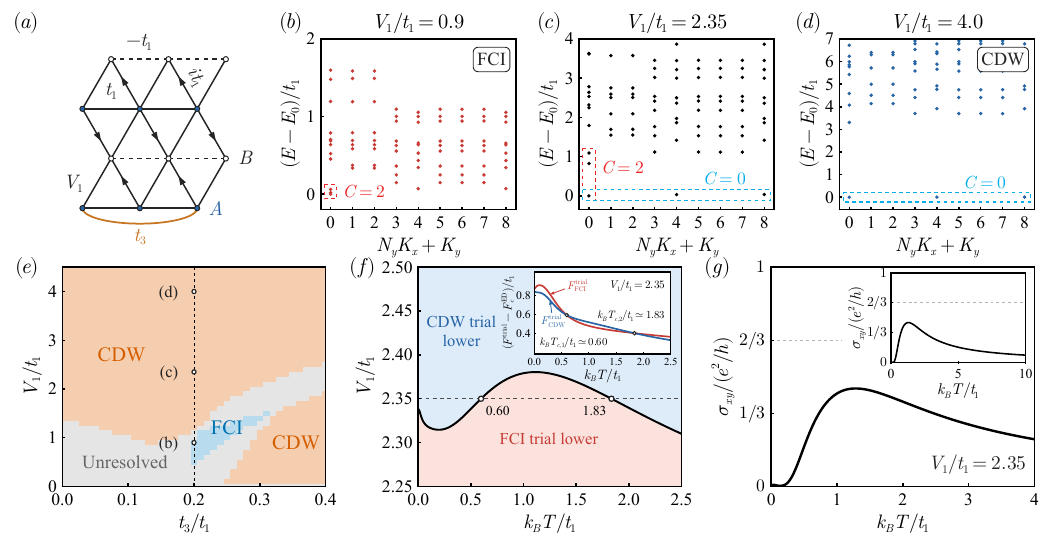}
 \caption{Spectrum, thermodynamics, and Hall response of the triangular-lattice model. (a) Visual representation of the triangular model. (b)--(d) Many-body spectra at $V_1/t_1=0.9$, $2.35$, and $4.0$, respectively. Dashed boxes mark the FCI (red, total $C=2$) and CDW (blue, total $C=0$) manifolds. In (c), the two triplets share the lowest $K=0$ state. (e) Ground-state phase diagram. Gray denotes unresolved regions, and dots on the $t_3/t_1=0.2$ line mark (b)--(d). We identify each phase from the momentum sectors of the three lowest states at zero boundary twist. (f) Comparison of the trial free energies constructed from the eigenstates in (b) for FCI and (d) for CDW. Red and blue indicate regions where the FCI and CDW trial free energies are lower, respectively. The black curve marks their equality. The inset shows both trial free energies relative to the exact free energy $F_c^{\mathrm{ED}}$ along the dashed line at $V_1/t_1=2.35$. (g) Hall conductivity at the parameters of (c), with a dashed guide at $2e^2/(3h)$. The inset shows the decay of $\sigma_{xy}$ beyond its peak up to $k_{\mathrm B}T/t_1=10$.}
 \label{fig:triangular}
\end{figure*}

\textit{Microscopic model on the triangular lattice.---} We consider spinless fermions on a triangular lattice with a two-site unit cell [Fig.~\ref{fig:triangular}(a)]. The Hamiltonian is~\cite{KourtisPRB2012Fractional, KourtisPRB2017Weyltype}
\begin{align}
H &=
\sum_{\bm k}\Psi_{\bm k}^{\dagger}h(\bm k)\Psi_{\bm k}
+V_1\sum_{\langle ij\rangle}n_i n_j,
\label{eq:triangular_hamiltonian}\\
h(\bm k) &=
2\sum_{j=1}^{3}\bigl[
t_1\tau_j\cos(\bm k\cdot\bm\delta_j)
+t_3\tau_0\cos(2\bm k\cdot\bm\delta_j)
\bigr].
\label{eq:triangular_bloch}
\end{align}
Here $\Psi_{\bm k}=(c_{\bm k A},c_{\bm k B})^{\mathsf T}$, $\tau_{1,2,3}$ are Pauli matrices in sublattice space, $\tau_0$ is the identity, and $\bm\delta_j$ are the nearest-neighbor displacement vectors. The amplitudes $t_1$ and $t_3$ describe nearest- and third-neighbor hopping, respectively, and $V_1>0$ is the nearest-neighbor repulsion, with $n_i=c_i^\dagger c_i$. We study six fermions on a $3\times3$ torus with 18 sites, at band filling $\nu=N_e/(N_xN_y)=2/3$.

The ground-state phase diagram [Fig.~\ref{fig:triangular}(e)] shows an FCI at intermediate repulsion and third-neighbor hopping. Strong repulsion or large third-neighbor hopping favors a CDW. At fixed $t_3/t_1=0.2$, increasing $V_1$ drives the system across this boundary. At $V_1/t_1=0.9$, the three lowest states form an FCI manifold with total Chern number $C=2$ [Fig.~\ref{fig:triangular}(b)]. At $V_1/t_1=4.0$, they form a CDW manifold with $C=0$ [Fig.~\ref{fig:triangular}(d)]. The near degeneracy of the CDW triplet reflects three charge configurations related by lattice translations~\cite{KourtisPRB2012Fractional,DevakulPRB2014Ground}. The corresponding momentum eigenstates lie at $\bm K=0,\pm\bm Q$, where $\bm Q=(\bm b_1+\bm b_2)/3$ is the ordering wave vector and $\bm b_{1,2}$ are the primitive reciprocal-lattice vectors. These momenta correspond to sectors $N_yK_x+K_y=0,4,8$ on the $3\times3$ torus [see Fig.~\ref{fig:sm_structure_factor}(a) of the SM~\footnote{See Supplemental Material for details of the honeycomb-lattice and R5G/hBN models, phase identification using many-body Chern numbers and static structure factors, larger-cluster phase diagrams, and derivations of the sector-weighted Hall response and the low- and high-temperature approximations to the free energy.}]. A larger cluster yields a qualitatively similar ground-state phase diagram~\cite{Note1}, with a shift in the FCI--CDW phase boundary.

To examine how entropy affects the competition between the FCI and CDW states, we first choose one set of parameters deep in the CDW and FCI phases, respectively, and obtain all the eigenstates $\{|n_s\rangle\}$ of the Hamiltonian for each set of parameters, where $s=\mathrm{FCI},\mathrm{CDW}$. Then we regard $\{|n_s\rangle\}$ as the trial states for the corresponding ensemble and evaluate the trial free energies for the Hamiltonian $H(V_1)$ with varying interaction strength,
\begin{equation}
F_s^{\mathrm{trial}}(T,V_1)
=-k_{\mathrm B}T\ln\sum_n
\exp\!\left[-\frac{\langle n_s|H(V_1)|n_s\rangle}
{k_{\mathrm B}T}\right].
\end{equation}
Since both sets of $\{|n_s\rangle\}$ are generally not the eigenstates of $H(V_1)$, the trial free energies provide upper bounds on the exact canonical free energy.

Figure~\ref{fig:triangular}(f) shows which trial ensemble has the lower free energy in the $V_1$--$T$ plane. The nonmonotonic boundary gives rise to reentrant behavior over a range of interaction strengths. At $V_1/t_1=2.35$, the CDW trial free energy is lower at low temperature. Upon heating, the FCI trial free energy falls below the CDW value at $k_{\mathrm B}T_{c,1}/t_1\simeq0.60$, before the ordering reverses at $k_{\mathrm B}T_{c,2}/t_1\simeq1.83$ [inset of Fig.~\ref{fig:triangular}(f)]. The more negative slope of the FCI trial free energy at the first crossing implies a larger entropy for the FCI trial ensemble. Although the crossing temperatures depend on the choice of reference parameters of $\{|n_s\rangle\}$, this variational comparison illustrates how entropy can favor the FCI at intermediate temperatures, suggesting the possibility of an entropy-driven reentrant transition.

Interestingly, the Hall conductivity calculated independently from the Kubo formula develops a broad maximum of about $0.45\,e^2/h$ within the temperature interval where the FCI trial free energy is lower [Fig.~\ref{fig:triangular}(g)]. This correspondence supports the interpretation that the enhanced Hall response upon heating originates from the thermal population of competing low-energy states. At higher temperatures, $\sigma_{xy}$ decreases toward zero as the Boltzmann weights become equal and the contributions to the Kubo response cancel [inset of Fig.~\ref{fig:triangular}(g)].  Figure~\ref{fig:overview}(b) maps $\sigma_{xy}(T)$ in the $V_1/t_1-T$ plane. The thermal crossover is particularly clear for $0.9\lesssim V_1/t_1 \lesssim 1.2$.

\begin{figure*}[t]
 \centering
 \includegraphics[trim={0.2cm 0.1cm 0.0cm 0.2cm},clip,width=0.9\textwidth]{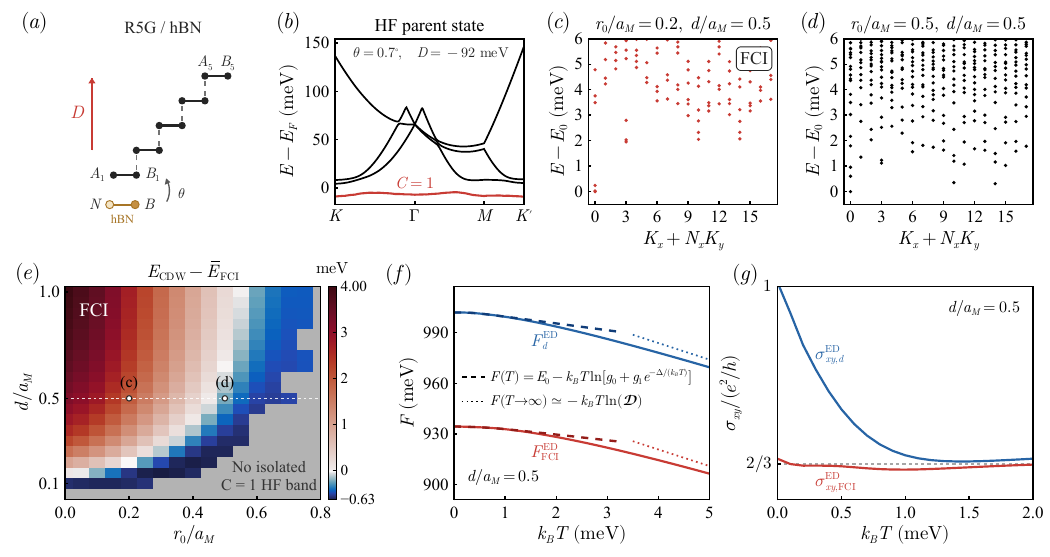}
 \caption{Temperature dependence of the Hall response in moir\'e rhombohedral pentalayer graphene. (a) Schematic of R5G/hBN with twist angle $\theta$ and displacement field $D$. (b) Hartree--Fock band structure with an isolated $C=1$ conduction band. (c),(d) Many-body spectra at $\nu=2/3$ for $r_0/a_M=0.2$ and $0.5$, respectively, with $d/a_M=0.5$. (e) Energy difference $E_{\mathrm{CDW}}-\overline{E}_{\mathrm{FCI}}$, where $E_{\mathrm{CDW}}$ is the lowest energy in sectors $K=10,14$ and $\overline{E}_{\mathrm{FCI}}$ is the average energy of the three lowest $K=0$ states. Gray denotes regions without an isolated $C=1$ HF band. (f) Canonical free energies from full ED (solid lines), together with the low-temperature two-level fits (dashed lines) and high-temperature slope guides (dotted lines). (g) Corresponding finite-temperature Hall conductivities. Red and blue curves in (f),(g) correspond to the parameters in (c) and (d), respectively.}
 \label{fig:moire_R5G}
\end{figure*}

\textit{Microscopic model on the honeycomb lattice.---}  An interacting generalized Haldane model on a honeycomb lattice supports competing AHC and FCI ground states~\cite{ChenSB2026Fractional}. The Hamiltonian is given by
\begin{equation}\label{eq:haldane_hamiltonian}
 H=\sum_{i<j}(t_{ij}c_i^\dagger c_j+\mathrm{H.c.})+\sum_{\ell=1}^{3}V_\ell\sum_{\langle ij\rangle_\ell}n_i n_j.
\end{equation}
The hopping amplitudes $t_1,t_2,t_3$ and repulsive interactions $V_1,V_2,V_3$ extend through third neighbors. At $\nu=1/3$, we fix $V_1=t_1$ and vary $V_2=V_3$. In the AHC regime, heating reduces the Hall conductivity from approximately $e^2/h$ toward the FCI value $e^2/(3h)$ [Fig.~\ref{fig:overview}(c)]. This behavior is consistent with entropy-driven competition between the AHC and FCI states. Further details are provided in the SM~\cite{Note1}.

\textit{R5G/hBN model.---}We consider rhombohedral pentalayer graphene (R5G) nearly aligned with an hBN substrate~\cite{Uzan2025hBN} as shown in Fig.~\ref{fig:moire_R5G}(a). We work in the spin-up sector of the graphene $K$ valley and measure the moir\'e Bloch momentum $\mathbf{k}$ relative to the folded $K$ point. For each moir\'e reciprocal lattice vector $\mathbf{G}$, the corresponding graphene momentum is $\mathbf{p}_{\mathbf{G}}=\mathbf{K}+\mathbf{k}+\mathbf{G}$, where $\mathbf{K}$ is the valley center in the graphene Brillouin zone.

In the plane-wave basis, the noninteracting Hamiltonian $H(\mathbf{k})$ has matrix elements
\begin{equation}
h_{\mathbf{G},\mathbf{G}'}(\mathbf{k}) =
\begin{pmatrix}
  \delta_{\mathbf{G},\mathbf{G}'}\,
  \sigma_x^\xi h^{\mathrm{hBN}} \sigma_x^\xi
  &
  T^{(\xi)}_{\mathbf{G}-\mathbf{G}'}
  \\[3pt]
  \bigl(T^{(\xi)}_{\mathbf{G}'-\mathbf{G}}\bigr)^\dagger
  &
  \delta_{\mathbf{G},\mathbf{G}'}\,
  h^{\mathrm{R5G}}(\mathbf{p}_{\mathbf{G}})
\end{pmatrix}.
\label{eq:R5GhBN}
\end{equation}
Here $h^{\mathrm{hBN}}=\operatorname{diag}(V_B,V_N)$, and $\sigma_x$ acts in the hBN sublattice space. The index $\xi$ specifies the alignment in the AA region of the moir\'e unit cell: for $\xi=0$, boron and nitrogen lie beneath the graphene $A_1$ and $B_1$ sites, respectively; for $\xi=1$, their positions are exchanged. The Fourier component $T^{(\xi)}_{\mathbf{Q}}$ describes the coupling between the first graphene layer and hBN, which transfers momentum $\mathbf{Q}$. The $10\times10$ graphene Hamiltonian has $2\times2$ sublattice blocks indexed by layers $\ell,\ell'=1,\ldots,5$, $[h^{\mathrm{R5G}}(\mathbf p)]_{\ell\ell'}=\delta_{\ell\ell'}[u_0(\mathbf p)+U_\ell]+\sum_{d=1}^{2}\bigl[\delta_{\ell',\ell+d}\,u_d(\mathbf p)+\delta_{\ell,\ell'+d}\,u_d^\dagger(\mathbf p)\bigr]$. Here $u_0$ describes intralayer hopping, $u_1$ and $u_2$ describe hopping between layers separated by one and two layer spacings, respectively, and $U_\ell$ is diagonal in the $(A,B)$ sublattice basis and contains the electric potential and surface potentials. We use the hopping and onsite-energy parameters of Ref.~\cite{Uzan2025hBN}; explicit matrix elements and parameter values are given in the SM~\cite{Note1}.

We model electron interactions by a softened Coulomb potential screened by a single metallic gate,
\begin{equation}
\label{eq:interaction}
V(\bm q)=\frac{e^2}{2\epsilon_0\kappa q}\,
e^{-q r_0}\left(1-e^{-2qd}\right),
\end{equation}
where $q=|\bm q|$ and $\kappa=4$ is the background dielectric constant. The length $r_0$ controls the short-distance softening, while the gate distance $d$ sets the scale for long-range screening. Both lengths are in units of the moir\'e lattice constant $a_M$. We treat the interaction within the self-consistent Hartree--Fock approximation~\cite{PengPRB2025Manybody}. For R5G/hBN, this calculation yields an isolated band with Chern number $C=1$ at $\nu=1$ [Fig.~\ref{fig:moire_R5G}(b)]. Assuming full spin and valley polarization, we project the interacting Hamiltonian onto this band and perform ED at $\nu=2/3$. For R5G/hBN, we retain the lowest 30 states in each momentum sector for both the thermal and intermediate-state sums in the Kubo formula, while using the complete projected many-body spectrum to compute the free energy.

Varying the softening length $r_0$ and gate distance $d$ at $\nu=2/3$ reveals competition between the FCI and charge-ordered states. At $r_0/a_M=0.2$ and $d/a_M=0.5$, the three lowest states lie in the momentum sector $K=K_x+N_xK_y=0$ and carry a total Chern number $C=2$, consistent with an FCI [Fig.~\ref{fig:moire_R5G}(c)]. At $r_0/a_M=0.5$, the ground state remains in $K=0$, while the lowest states in $K=10,14$ fall below the second $K=0$ state [Fig.~\ref{fig:moire_R5G}(d)]. The enhanced charge correlations at the corresponding wave vectors [Fig.~\ref{fig:sm_structure_factor}(c)] indicate a tendency toward charge ordering. Figure~\ref{fig:moire_R5G}(e) maps the energy difference $E_{\mathrm{CDW}}-\overline{E}_{\mathrm{FCI}}$, where $E_{\mathrm{CDW}}$ is the lowest energy in the $K=10,14$ sectors and $\overline{E}_{\mathrm{FCI}}$ is the average energy of the three lowest $K=0$ states. Along the white dashed line at $d/a_M=0.5$, increasing $r_0/a_M$ weakens the short-range repulsion that favors Laughlin correlations~\cite{HaldanePRL1983Fractional} and lowers the charge-ordered states relative to the FCI manifold. 

Figure~\ref{fig:moire_R5G}(f) shows the canonical free energies obtained from the complete many-body spectra of  Figs.~\ref{fig:moire_R5G}(c) and (d). The high-temperature limit of the free energy approaches a general asymptotic form $F(T)\simeq\overline{E}-k_{\mathrm B}T\ln\mathcal D$, where $\overline{E}=\operatorname{Tr}H/\mathcal D$ is the infinite-temperature mean energy and $\mathcal D=\binom{18}{12}=18\,564$ is the Hilbert-space dimension~\cite{Note1}, which is valid for both phases as shown by the dotted lines on the right in Figure~\ref{fig:moire_R5G}(f). On the other hand, the low-temperature free energies depend sensitively on the phases. We approximate the low-temperature free energy by assuming a simple two-level spectrum with degeneracies, which was detailed in Ref.~\cite{Note1}. Through fitting this simple model, which is shown by the dashed lines on the left in Figure~\ref{fig:moire_R5G}(f), we find that the spectrum in Fig.~\ref{fig:moire_R5G}(d) could have a more rapid decrease in free energy compared to Fig.~\ref{fig:moire_R5G}(c), while its free energy at $T=0$ is higher. This might explain the possible crossing of the free energy of the FCI and AHC ensembles, which results in the thermal phase transition.

Figure~\ref{fig:moire_R5G}(g) shows the corresponding Hall response. At $r_0/a_M=0.2$, the Hall conductivity remains close to $2e^2/(3h)$ over the temperature range shown. At $r_0/a_M=0.5$, the enhanced low-temperature Hall response decreases toward $2e^2/(3h)$ upon heating, in qualitative agreement with experiment~\cite{Li2026Competing}. Together with the enhanced charge correlations, the large low-temperature Hall response suggests a tendency toward an anomalous Hall crystal, although its topological character remains unresolved on the present cluster~\cite{Note1}. Figure~\ref{fig:overview}(d) shows that this thermal crossover persists over a range of interaction parameters, with $\sigma_{xy}(0)>0.9\,e^2/h$ throughout the sampled interval $0.5\lesssim r_0/a_M\lesssim0.6$.


\textit{Thermodynamic limit.---} An important question is whether the entropy-driven Hall crossover observed in our finite-size calculations persists in the thermodynamic limit. Unlike the excitation gaps within each phase, which can remain finite with increasing system size, the energy separation between the competing phases is extensive. Consequently, at fixed parameters on the charge-ordered side of the phase boundary, the FCI manifold need not remain spectrally isolated from the charge-ordered excitations. The thermodynamic competition, however, is governed by the free-energy densities, $\Delta f(T)=\Delta e_0-\int_0^T \Delta s(T')dT'$, where $\Delta e_0$ and $\Delta s$ denote the differences (FCI minus charge-ordered state) in ground-state energy and entropy per unit cell, respectively. Since $\Delta e_0$ can be made arbitrarily small by approaching the zero-temperature phase boundary, even a modest entropy advantage from bulk excitations can stabilize the FCI at temperatures where its Hall response remains approximately quantized. This mechanism does not require spectral isolation of the competing manifolds. Importantly, the Hall crossover temperature is not universal: it is set by $\Delta e_0$ and $\Delta s$, which depend on the low-energy spectra of the competing phases, and is therefore tunable in experiments.

A further finite-size effect is the splitting of the FCI manifold and the dependence of its energies on boundary twists. Although these effects complicate the identification of the competing ensembles, our twist-averaged Kubo calculation neither assumes exact degeneracy nor requires assigning individual eigenstates to either phase. While the convergence of the free-energy densities cannot be established for the system sizes accessible to ED, the emergence of a fractional Hall response upon heating across three distinct microscopic models, together with its observation in experiments, supports the physical relevance of the proposed mechanism.

\textit{Discussion.---} While our ED calculations establish the finite-temperature Hall response, identifying the microscopic origin of the proposed FCI stabilization requires comparing the low-energy excitations of the competing phases. Soft magnetorotons could enhance FCI entropy~\cite{Kim2026Entropydriven,LongPRB2026Spectra}. However, the magnetoroton mode is not resolved in our R5G/hBN spectra, so the entropy cannot yet be attributed to a specific set of low-energy modes and must be evaluated numerically from all states contributing in the relevant temperature range. Further study of the R5G/hBN system may reveal a model with a well-separated magnetoroton mode that can be described by analytical wave functions. In that case, composite-fermion approaches~\cite{HuPRB2024Hyperdeterminants,Pu2026Composite,Ding2026Composite,May-Mann2026Skyrmion} offer a promising route to comparing the excitation spectra and the free energies of these phases. Further progress can be made following this direction if an accurate and systematic trial state construction can be achieved for excited states and ground states of both FCI and AHC similar to Ref.~\cite{BalramPRB2013State}, such that the entropy and free energy of each ensemble can be calculated separately.

Another factor that may play a key role in the thermal crossover is disorder: thermal release of impurity-bound carriers can change the effective Chern-band filling~\cite{HuangPRB2026Impurityinduced}. Although our twist-averaged Kubo approach can incorporate disorder, the loss of momentum-sector decomposition and the need for disorder averaging severely restrict accessible system sizes. Experimentally, the temperature-dependent chemical potential near $\nu=2/3$ could independently probe the entropy across the Hall crossover, as demonstrated in graphene Landau levels~\cite{AssoulinePRX2026Entropy}.  If the aforementioned trial-state construction can be generalized to impurity-bound states \cite{PuPRL2022Anderson}, the free energy for each ensemble can be calculated with disorder included, thus giving a more realistic and comprehensive evaluation of the entropy competition as the temperature increases.  While disorder may influence current experiments, our study focused on intrinsic competition between clean phases. This choice was motivated in part by the remarkable progress in 2D material quality, exemplified by the improvement in graphene mobility in the past two decades~\cite{RhodesNM2019Disorder, DomaretskiyN2025Proximity}.  

\let\oldaddcontentsline\addcontentsline 
\renewcommand{\addcontentsline}[3]{} 
\begin{acknowledgments}
\textit{Acknowledgments.---} We thank Alexander Seidel for helpful discussions. This work was supported by a seed grant initiative from the Center for Quantum Leaps at Washington University in St. Louis. YO acknowledges funding from ISF Grant No. 1914/24,  the ISF–MAFAT Quantum Science and Technology program (Grant No. 2478/24), the Minerva Stiftung, and the Deutsche Forschungsgemeinschaft (DFG) via CRC/Transregio 183.

\end{acknowledgments}


\bibliography{refs}
\let\addcontentsline\oldaddcontentsline 









\author{Liangtao Peng}
\thanks{These authors have contributed equally to this work.}
\affiliation{Department of Physics, Washington University in St. Louis, St. Louis, Missouri 63130, USA}

\author{Songyang Pu}
\thanks{These authors have contributed equally to this work.}
\affiliation{Department of Physics, Washington University in St. Louis, St. Louis, Missouri 63130, USA}

\author{Yuval Oreg}
\affiliation{Department of Condensed Matter Physics, Weizmann Institute of Science, Rehovot, Israel 7610001}

\author{Shaffique Adam}
\affiliation{Department of Physics, Washington University in St. Louis, St. Louis, Missouri 63130, USA}

\date{\today}

\maketitle

\clearpage
\onecolumngrid
\begin{center}
\textbf{\Large Supplemental Material for ``Entropy-driven crossovers in topological systems''}
\end{center}
 
\setcounter{equation}{0}
\setcounter{figure}{0}
\setcounter{table}{0}
\setcounter{page}{1}
\setcounter{secnumdepth}{2}
\makeatletter
\renewcommand{\thepage}{S\arabic{page}}
\renewcommand{\thesection}{S\arabic{section}}
\renewcommand{\theequation}{S\arabic{equation}}
\renewcommand{\thefigure}{S\arabic{figure}}
\renewcommand{\thetable}{S\arabic{table}}

\tableofcontents
\vspace{1cm}


\section{Thermal weights of the competing phases in the Hall response}
\label{sec:hall_ensemble_weights}

We derive Eq.~\ref{eq:sigma} by grouping the thermal occupations in the twist-averaged Kubo formula, Eq.~\ref{eq:thermal_hall_conductivity_simplified}. At a fixed boundary twist $\bm\theta$, suppose that the exact many-body eigenstates can be divided into two disjoint ensembles, a charge-ordered ensemble $\mathrm C$ and an FCI ensemble $\mathrm F$. For $\alpha=\mathrm C,\mathrm F$, define
\begin{equation}
Z_\alpha(\bm\theta)=\sum_{n\in\alpha}e^{-\beta E_n(\bm\theta)},
\quad
P_\alpha(\bm\theta)=\frac{Z_\alpha(\bm\theta)}{Z(\bm\theta)},
\end{equation}
where $Z=Z_{\mathrm C}+Z_{\mathrm F}$ and $\beta=(k_{\mathrm B}T)^{-1}$. The probability of occupying a state $n\in\alpha$ is the probability $P_\alpha$ of occupying its ensemble times its conditional Boltzmann weight $e^{-\beta E_n}/Z_\alpha$. The corresponding conditional Hall kernel is
\begin{equation}
\mathcal K_\alpha(\bm\theta,T)
=\sum_{n\in\alpha}
\frac{e^{-\beta E_n(\bm\theta)}}{Z_\alpha(\bm\theta)}
\,\mathcal K_n(\bm\theta).
\end{equation}
The restriction to $\alpha$ applies only to the thermally occupied state $n$. The Kubo kernel $\mathcal K_n$ retains all virtual intermediate states $m\ne n$, including those in the other ensemble. For graphene, both sums are truncated as specified in the main text.

With the normalized twist average
$\langle X\rangle_{\bm\theta}=(2\pi)^{-2}\int_{[0,2\pi)^2}d^2\theta\,X$,
Eq.~\ref{eq:thermal_hall_conductivity_simplified} gives the exact decomposition
\begin{align}
\frac{\sigma_{xy}(T)}{e^2/h}
=2\pi\sum_\alpha
  \big\langle P_\alpha\,\mathcal K_\alpha\big\rangle_{\bm\theta}, \quad
\frac{\sigma_\alpha(T)}{e^2/h}
=2\pi\big\langle\mathcal K_\alpha\big\rangle_{\bm\theta}.
\end{align}
When the relative weights $P_\alpha$ depend weakly on twist, we can replace each by its twist average. This approximation neglects the covariance of $P_\alpha$ with $\mathcal K_\alpha$ over boundary twists and becomes exact for twist-independent weights. Writing these nearly constant weights as $Z_\alpha/(Z_{\mathrm C}+Z_{\mathrm F})$ gives Eq.~\ref{eq:sigma},
\begin{equation}
\sigma_{xy}(T)\simeq
\frac{Z_{\mathrm C}\,\sigma_{\mathrm C}(T)
     +Z_{\mathrm F}\,\sigma_{\mathrm F}(T)}
     {Z_{\mathrm C}+Z_{\mathrm F}}.
\end{equation}
The relative weight $Z_{\mathrm F}/Z_{\mathrm C}
=e^{-\beta(F_{\mathrm F}-F_{\mathrm C})}$ is therefore set by the restricted free energies, while each $\sigma_\alpha(T)$ retains its own temperature dependence. If the two ensembles describe only part of the spectrum, the remaining states enter the exact decomposition as a third ensemble. The two-ensemble expression then also requires their thermal weight and their contribution to the Hall response to be negligible.

\section{Low-temperature expansion of the canonical free energy}
\label{sec:sm-low-temperature-free-energy}

At low temperatures, the canonical free energy is governed by the low-energy part of the many-body spectrum. At fixed particle number and boundary twists, let $E_0$ denote the ground-state energy and $E_j$ the distinct excited-state energies, with corresponding degeneracies $g_0$ and $g_j$, respectively. Writing $\tau=k_{\mathrm B}T$ and $\Delta_j=E_j-E_0$, the canonical partition function takes the form
\begin{equation}
Z=\sum_{j=0}^{\vphantom{1}} g_j e^{-E_j/\tau}
=e^{-E_0/\tau}
\left[g_0+\sum_{j\geq 1}g_j e^{-\Delta_j/\tau}\right].
\end{equation}
The corresponding free energy is
\begin{equation}
F(T)=E_0-\tau\ln\left[g_0+
\sum_{j\geq 1}g_j e^{-\Delta_j/\tau}\right].
\end{equation}

When the thermal population of higher-energy states is negligible, we approximate the spectrum by the ground-state manifold and a single excited manifold separated by an energy gap $\Delta$. Retaining only these two contributions gives
\begin{equation}
Z\simeq e^{-E_0/\tau}
\left[g_0+g_1e^{-\Delta/\tau}\right],
\end{equation}
from which we obtain the two-level approximation
\begin{equation}
F(T)\simeq E_0-k_{\mathrm B}T
\ln\left[g_0+g_1e^{-\Delta/(k_{\mathrm B}T)}\right].
\label{eq:sm-low-temperature-free-energy}
\end{equation}
Here $E_0=F(0)$ is the zero-temperature free energy, $g_0$ and $g_1$ are the degeneracies of the ground and excited manifolds, respectively, and $\Delta$ is the energy separation between them. To examine the low-temperature behavior, we rewrite Eq.~\ref{eq:sm-low-temperature-free-energy} as
\begin{equation}
F(T)\simeq E_0-\tau\ln g_0
-\tau\ln\left(1+\frac{g_1}{g_0}e^{-\Delta/\tau}\right).
\end{equation}
For $(g_1/g_0)e^{-\Delta/\tau}\ll1$, expanding the logarithm using
$\ln(1+x)=x+O(x^2)$ yields
\begin{equation}
F(T)\simeq E_0-\tau\ln g_0
-\tau\frac{g_1}{g_0}e^{-\Delta/\tau}
+O\!\left(\tau e^{-2\Delta/\tau}\right).
\end{equation}
The linear term reflects the ground-state entropy $S_0=k_{\mathrm B}\ln g_0$, while the leading exponentially suppressed correction arises from thermal occupation of the excited manifold. A larger excited-state degeneracy or a smaller excitation gap enhances this contribution and lowers the free energy upon heating.

In our numerical calculations, the low-energy manifolds generally exhibit finite-size splittings, and several excited states may contribute within the temperature range of interest. We therefore use Eq.~\ref{eq:sm-low-temperature-free-energy} as an effective description of the low-temperature free energy. We fix $E_0$ to the ground-state energy obtained from exact diagonalization and determine $g_0$, $g_1$, and $\Delta$ by a least-squares fit to the canonical free energy computed from the complete many-body spectrum. The fitted degeneracies represent effective statistical weights and need not be integers. Similarly, $\Delta$ characterizes the energy scale of thermally accessible excitations and need not coincide with the lowest many-body excitation gap or the energy separation between the competing manifolds.

For the triangular-lattice model [Fig.~\ref{fig:sm_triangular_thermodynamics}(b)], we perform the fits over $0<k_{\mathrm B}T/t_1\leq2$ and extrapolate the fitted curves to $k_{\mathrm B}T/t_1=3$. The fits yield $(g_0,g_1,\Delta/t_1)=(28.34,728.5,3.57)$, $(4.81,371.2,3.87)$, and $(3.13,335.1,6.94)$ for $V_1/t_1=0.9$, $2.35$, and $4.0$, respectively. The large effective degeneracies at weak repulsion reflect the substantial contribution of low-lying excitations within the fitting window. As $V_1$ increases, $g_0$ approaches the threefold degeneracy of the CDW ground-state manifold, while the increase in $\Delta$ suppresses the thermal population of excited states at strong repulsion.

For R5G/hBN [Fig.~\ref{fig:moire_R5G}(f)], we perform the fits over $0<k_{\mathrm B}T\leq1\,\mathrm{meV}$ and extrapolate the fitted curves to $k_{\mathrm B}T=3.2\,\mathrm{meV}$. The fits yield $(g_0,g_1,\Delta/\mathrm{meV})=(2.40,29.1,2.44)$ and $(1.70,55.0,1.64)$ for $r_0/a_M=0.2$ and $0.5$, respectively. The smaller excitation energy and larger effective excited-state degeneracy at $r_0/a_M=0.5$ enhance the thermal population of excited states, leading to a more rapid increase in entropy upon heating.

\section{High-temperature expansion of the canonical free energy}
\label{sec:high_temperature_free_energy}

Let $\tau=k_{\mathrm B}T$, and let $\{E_n\}_{n=1}^{D}$ be the many-body energies entering the canonical trace at fixed particle number. The sum runs over all momentum sectors and counts each degenerate state separately. The partition function and free energy are
\begin{equation}
Z(\tau)=\sum_{n=1}^{D}e^{-E_n/\tau}, \quad F(\tau)=-\tau\ln Z(\tau).
\end{equation}

At infinite temperature, each state has probability $1/D$. We denote the corresponding average by $\langle A\rangle_\infty=D^{-1}\sum_n A_n$. Writing $\overline E=\langle E\rangle_\infty$ and $\delta E_n=E_n-\overline E$, we obtain
\begin{equation}
Z(\tau)=De^{-\overline E/\tau}
\left\langle e^{-\delta E/\tau}\right\rangle_\infty .
\end{equation}
The term linear in $1/\tau$ in the remaining average vanishes because $\langle\delta E\rangle_\infty=D^{-1}\sum_n E_n-\overline E=0$. Expanding the exponential therefore gives
\begin{equation}
\left\langle e^{-\delta E/\tau}\right\rangle_\infty
=1+\frac{\operatorname{Var}_\infty(E)}{2\tau^2}
+O(\tau^{-3}),
\qquad
\operatorname{Var}_\infty(E)
=\frac{1}{D}\sum_{n=1}^{D}(E_n-\overline E)^2 .
\end{equation}
Using $\ln(1+x)=x+O(x^2)$ and multiplying by $-\tau$ yields
\begin{equation}
F(\tau)
=-\tau\ln D+\overline E
-\frac{\operatorname{Var}_\infty(E)}{2\tau}
+O(\tau^{-2}).
\label{eq:high_temperature_free_energy}
\end{equation}

The leading slope reflects the infinite-temperature entropy $S_\infty=k_{\mathrm B}\ln\mathcal D$, while the spectral variance determines the leading correction to the linear behavior. For the triangular-lattice and R5G/hBN models, the complete canonical traces contain $\mathcal D=\binom{18}{6}=\binom{18}{12}=18\,564$ states. Both models therefore share the same asymptotic slope $\mathrm{d}F/\mathrm{d}(k_{\mathrm B}T)\to-\ln\mathcal D$.

\section{Identification of the many-body phases}
\label{sec:phase_diagnostics}

We characterize the low-energy states by their static charge structure factor and many-body Chern number. The structure factor identifies the wave vector favored by charge correlations, even when a finite-system momentum eigenstate has uniform mean density. The Chern number measures the Hall response of a selected manifold under flux insertion. We use these diagnostics together to distinguish an FCI, a charge-density wave (CDW), and an AHC.

\begin{figure*}[t]
    \centering
    \graphicspath{{figs/}{plots/}}
    \includegraphics[width=\textwidth]{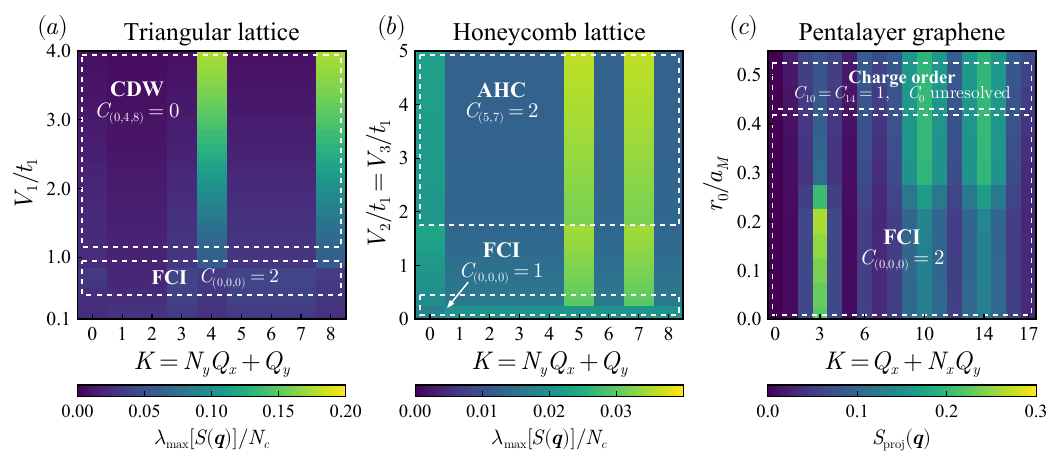}
    \caption{Charge correlations and many-body Chern numbers in the three microscopic models. The color maps show the ground-state static structure factor at zero boundary twist along the interaction cuts of Fig.~\ref{fig:overview}(b)--(d). (a),(b) Increasing repulsion enhances the charge correlations at $K=4,8$ on the triangular lattice and $K=5,7$ on the honeycomb lattice, consistent with the development of CDW and AHC order, respectively. (c) In R5G/hBN, increasing $r_0/a_M$ shifts the dominant charge correlations from $K=3$ to $K=10,14$. The horizontal index $K$ labels momentum transfer, whereas the subscripts of $C$ indicate the total-momentum sectors of the selected many-body states.}
    \label{fig:sm_structure_factor}
\end{figure*}

Figure~\ref{fig:sm_structure_factor} shows the structure factor of the absolute ground state at zero boundary twist. For a $g_0$-fold degenerate ground state, we use the equal-weight expectation value $\langle O\rangle_0=g_0^{-1}\operatorname{Tr}(P_0O)$, where $P_0$ projects onto the ground eigenspace. For the triangular and honeycomb lattices, we resolve the density on the two sublattices $\alpha=A,B$,
\begin{align}
\rho_\alpha(\bm q)
&=\sum_{\bm R}e^{i\bm q\cdot\bm R}n_{\bm R\alpha},\\
S_{\alpha\beta}(\bm q)
&=\frac{1}{N_c}
\left\langle
\delta\rho_\alpha(-\bm q)\,\delta\rho_\beta(\bm q)
\right\rangle_0,
\end{align}
where $N_c=N_xN_y$ is the number of unit cells and $\delta O=O-\langle O\rangle_0$. We plot $s(\bm q)=\lambda_{\max}[S(\bm q)]/N_c$, which selects the strongest charge modulation across the two sublattices. For R5G/hBN, we instead use the density projected into the same Hartree--Fock (HF) band as the ED Hamiltonian,
\begin{align}
\bar\rho_{\bm q}
&=\sum_{\bm k}\Lambda(\bm k,\bm q)\,
d^\dagger_{[\bm k+\bm q]}d_{\bm k},\\
S_{\mathrm{proj}}(\bm q)
&=\frac{1}{2N_e}
\left\langle
\bigl\{\delta\bar\rho_{-\bm q},\delta\bar\rho_{\bm q}\bigr\}
\right\rangle_0 .
\end{align}
Here $\Lambda$ is the HF-band density form factor and $[\bm k+\bm q]$ denotes folding into the moir\'e Brillouin zone. Long-range charge order at $\bm Q$ would give a nonzero limit of $s(\bm Q)$ for the lattice models or $S_{\mathrm{proj}}(\bm Q)/N_e$ for graphene as the system size increases. On the clusters studied here, the peak identifies the preferred ordering wave vector.

To compute the many-body Chern number, we impose boundary twists $\bm\theta=(\theta_x,\theta_y)\in[0,2\pi)^2$ and diagonalize the Hamiltonian on a uniform twist grid~\cite{NiuPRB1985Quantized}. For a manifold $\mathcal M$ of $m$ states, we form the overlap matrix between neighboring grid points and its normalized determinant~\cite{FukuiJotPSoJ2005Chern},
\begin{align}
[M_\mu(\bm\theta)]_{ab}
&=\langle\Psi_a(\bm\theta)
  |\Psi_b(\bm\theta+\bm\delta_\mu)\rangle,\\
U_\mu(\bm\theta)
&=\frac{\det M_\mu(\bm\theta)}{|\det M_\mu(\bm\theta)|},
\end{align}
where $\bm\delta_\mu$ is one grid step in direction $\mu$. We identify opposite edges of the grid by the corresponding large gauge transformation. For R5G/hBN, the overlaps include the twist dependence of the underlying HF orbitals. With the convention $\mathcal A_\mu=i\Psi^\dagger\partial_{\theta_\mu}\Psi$, summing the Berry flux over plaquettes gives
\begin{equation}
C_{\mathcal M}
=-\frac{1}{2\pi}\sum_{\bm\theta}
\operatorname{Arg}\!\left[
\frac{U_x(\bm\theta)\,U_y(\bm\theta+\bm\delta_x)}
     {U_y(\bm\theta)\,U_x(\bm\theta+\bm\delta_y)}
\right].
\label{eq:sm_many_body_chern}
\end{equation}
This expression is invariant under changes of basis within $\mathcal M$. For an isolated ground manifold with equal weights, the twist-averaged Hall conductivity is $(C_{\mathcal M}/m)e^2/h$. We check ground-state isolation by comparing the highest energy in $\mathcal M$ with the lowest omitted energy at each twist. A crossing with a different momentum sector can preserve the Chern number of the selected subspace while changing which states are lowest.

On the triangular lattice, the FCI regime exhibits relatively weak charge correlations, with three low-lying states in the $K=0$ sector carrying a total Chern number $C_{\mathcal M}=2$. As $V_1/t_1$ increases, the structure factor develops pronounced peaks at $K=4,8$, corresponding to the ordering wave vectors $\pm(\bm b_1+\bm b_2)/3$ [Fig.~\ref{fig:sm_structure_factor}(a)]. At strong repulsion, the three lowest states occupy the momentum sectors $(0,4,8)$ and carry $C_{\mathcal M}=0$, consistent with the CDW phase.

On the honeycomb lattice, at small $V_2=V_3$, the structure factor exhibits weak momentum dependence, and the three low-lying states in the $K=0$ sector carry $C_{\mathcal M}=1$, consistent with the $\nu=1/3$ FCI. As the interaction strength increases, pronounced peaks emerge at $K=5,7$ [Fig.~\ref{fig:sm_structure_factor}(b)]. The ground-state doublet occupies these two momentum sectors and carries $C_{\mathcal M}=2$. The coexistence of strong charge correlations and an integer Hall response supports the AHC assignment.

For R5G/hBN at small $r_0/a_M$, the three lowest states lie in the $K=0$ sector and carry $C_{\mathcal M}=2$, consistent with the $\nu=2/3$ FCI. Although the structure factor peaks at $K=3$, the lowest state in this momentum sector lies well above the FCI manifold. As $r_0/a_M$ increases, the dominant charge correlations shift to $K=10,14$ [Fig.~\ref{fig:sm_structure_factor}(c)], accompanied by the emergence of low-lying states in the corresponding momentum sectors. These observations support the development of charge order, while its topological character remains unresolved on this cluster.

\begin{figure*}[t]
  \centering
  \graphicspath{{figs/}{plots/}}
  \includegraphics[width=1.0\textwidth]{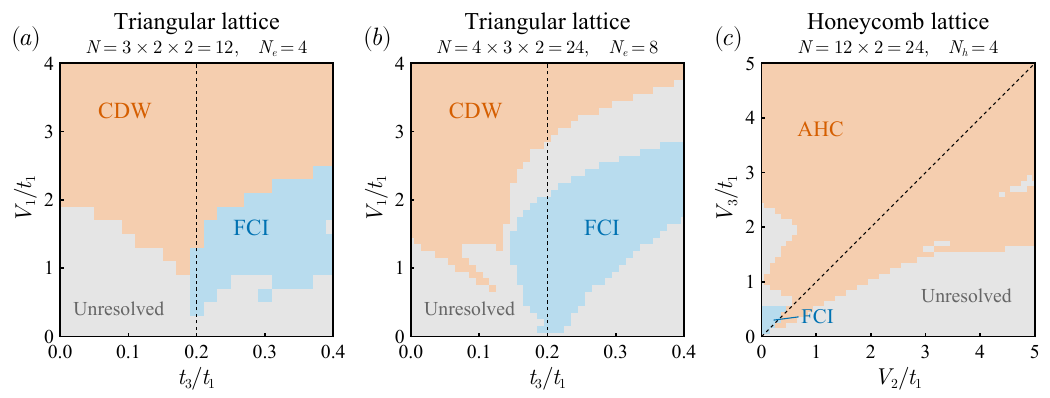}
  \caption{Ground-state phase diagrams for different cluster sizes. (a),(b) Triangular lattice at $\nu=2/3$ on $3\times2$ and $4\times3$
  clusters, respectively. (c) Tilted honeycomb cluster with 12 unit cells
  at $\nu=1/3$ and $V_1=t_1$. The site count $N$ includes both sublattices.
  Blue denotes the FCI and gray marks unresolved points. Orange denotes
  the CDW in (a),(b) and the AHC in (c). Dashed lines mark $t_3/t_1=0.2$
  in (a),(b) and $V_2=V_3$ in (c).}
  \label{fig:sm_larger_phase_diagrams}
\end{figure*}

\section{Ground-state phase diagrams for different cluster sizes}
\label{sec:sm_larger_phase_diagrams}

We repeated the exact-diagonalization calculations on triangular clusters with six and twelve unit cells and a honeycomb cluster with twelve unit cells. We retained both bands and used the same fillings and hopping parameters as on the nine-cell clusters. Figure~\ref{fig:sm_larger_phase_diagrams}(a) shows the rectangular $3\times2$ triangular cluster with four fermions at $\nu=2/3$. On this cluster, the FCI and CDW triplets occupy the same momentum sectors $K=(0,2,4)$, where $K=N_yK_x+K_y$. For a triplet that remains isolated on the $8\times8$ twist grid, we identify the FCI by its total Chern number $C=2$ and the CDW by $C=0$ together with dominant peaks in the zero-twist charge structure factor at $K=2,4$.

On the $4\times3$ triangular cluster with eight fermions [Fig.~\ref{fig:sm_larger_phase_diagrams}(b)], we use the momenta of the three lowest states when a gap separates them from the fourth state at zero twist. The pattern $(0,1,2)$ identifies the FCI triplet, whose total Chern number is $C=2$ at $t_3/t_1=0.2$ and $V_1/t_1=1$. At stronger repulsion, we label the $(5,6,10)$ momentum pattern as CDW. The $3\times2$ and $4\times3$ clusters reproduce the qualitative features of the $3\times3$ ground-state phase diagram, although the FCI--CDW phase boundary shifts with system size.

Figure~\ref{fig:sm_larger_phase_diagrams}(c) shows the honeycomb lattice with four holes at $\nu=1/3$ and $V_1=t_1$ on a tilted torus with periods $2\bm a_1+2\bm a_2$ and $-2\bm a_1+4\bm a_2$. We take the lowest state in each of the sectors $K=0,5,8$, corresponding to $\bm k=\bm 0,\pm(\bm b_1-\bm b_2)/3$, and denote their total Chern number by $C_{(0,5,8)}$. We label a point FCI when these are the three lowest states at zero twist, a gap separates them from the fourth state, and $C_{(0,5,8)}=1$. We label a point AHC when a zero-twist ground state lies in $K=5$ or $8$ and $C_{(0,5,8)}=2$. The nine- and twelve-cell honeycomb clusters likewise yield qualitatively similar ground-state phase diagrams, with a shift in the FCI--AHC phase boundary.

\section{Ground-state energy and thermodynamics of the triangular-lattice model}
\label{sec:sm_triangular_thermodynamics}

\begin{figure*}[t]
    \centering
    \includegraphics[width=0.8\textwidth]{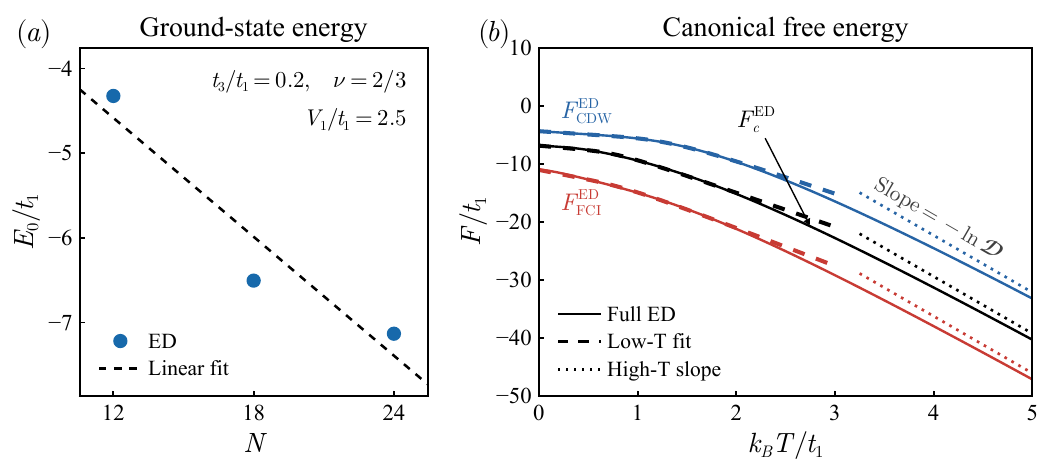}
    \caption{Ground-state energy and thermodynamics of the triangular-lattice model at $\nu=2/3$ and $t_3/t_1=0.2$.
    (a) Ground-state energy versus the number of lattice sites $N$ at $V_1/t_1=2.5$. The dashed line is a linear fit.
    (b) Exact canonical free energies (solid lines) at $V_1/t_1=0.9$ (red), $2.35$ (black), and $4.0$ (blue), corresponding to Figs.~\ref{fig:triangular}(b)--(d) of the main text. The dashed curves are fitted over $0<k_{\mathrm B}T/t_1\leq 2$ and extrapolated to $k_{\mathrm B}T/t_1=3$, and dotted lines indicate the common high-temperature slope $-\ln\mathcal D$.}
    \label{fig:sm_triangular_thermodynamics}
\end{figure*}

Figure~\ref{fig:sm_triangular_thermodynamics}(a) shows the ground-state energy $E_0$ as a function of the number of lattice sites $N=2N_xN_y$ at fixed filling $\nu=2/3$, $t_3/t_1=0.2$, and $V_1/t_1=2.5$. We consider three cluster geometries, $3\times2$, $3\times3$, and $4\times3$, retaining both bands. The ground-state energy decreases approximately linearly with system size, consistent with its extensive character. The deviations from the linear fit reflect finite-size effects that remain appreciable for the accessible clusters.

Figure~\ref{fig:sm_triangular_thermodynamics}(b) shows the exact canonical free energies corresponding to the three interaction strengths in Figs.~\ref{fig:triangular}(b)--(d) of the main text. For each Hamiltonian, we retain the complete many-body spectrum of the $3\times3$ cluster at zero boundary twist and compute
\begin{equation}
F^{\mathrm{ED}}(T)=-k_{\mathrm B}T
\ln\sum_{n=1}^{\mathcal D}
e^{-E_n/(k_{\mathrm B}T)},
\end{equation}
where $\mathcal D=\binom{18}{6}=18\,564$ is the Hilbert-space dimension. These curves correspond to three different Hamiltonians, whereas the trial free energies in Fig.~\ref{fig:triangular}(f) of the main text are evaluated for the same Hamiltonian at each interaction strength.

To characterize the low-energy excitations, we fit the exact free energies over $0<k_{\mathrm B}T/t_1\leq2$ using the two-level approximation
\begin{equation}
F(T)\simeq E_0-k_{\mathrm B}T
\ln\left[g_0+g_1e^{-\Delta/(k_{\mathrm B}T)}\right].
\end{equation}
We fix $E_0$ to the exact ground-state energy and treat $g_0$, $g_1$, and $\Delta$ as fitting parameters. The fitted excitation energies are $\Delta/t_1\simeq3.57$, $3.87$, and $6.94$ for $V_1/t_1=0.9$, $2.35$, and $4.0$, respectively. The larger effective excitation energy in the CDW regime suppresses the thermal population of excited states over the fitting range. Here $g_0$ and $g_1$ represent effective statistical weights that account for the distribution of many-body levels within each manifold.

At high temperatures, the free energy approaches the asymptotic form
\begin{equation}
F(T)\simeq\overline{E}-k_{\mathrm B}T\ln\mathcal D,
\end{equation}
where $\overline{E}=\operatorname{Tr}H/\mathcal D$ is the infinite-temperature mean energy. Since all three Hamiltonians share the same Hilbert-space dimension, their free energies approach a common high-temperature slope $-\ln\mathcal D$, as indicated by the dotted lines in Fig.~\ref{fig:sm_triangular_thermodynamics}(b).

\section{Microscopic model on the honeycomb lattice}
\label{sm:honeycomb_model}

\begin{figure*}[t]
    \centering
    \includegraphics[width=0.95\textwidth]{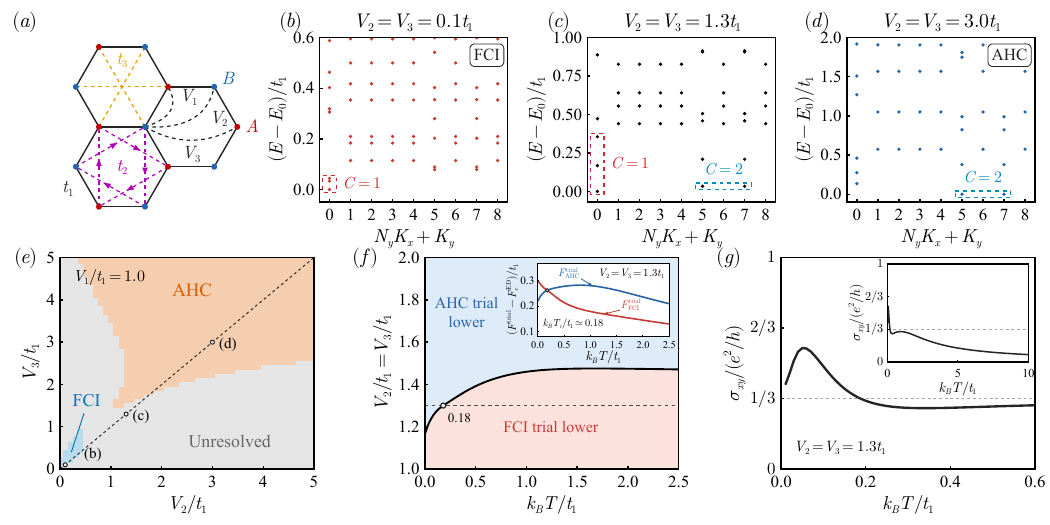}
    \caption{Spectrum, thermodynamics, and Hall response of the honeycomb-lattice model at $\nu=1/3$. (a) Hopping amplitudes and interaction bonds. (b)--(d) Many-body spectra at $V_2=V_3=0.1t_1$, $1.3t_1$, and $3t_1$, respectively. Dashed boxes mark the FCI (red, total $C=1$) and AHC (blue, total $C=2$) manifolds. (e) Ground-state phase diagram at $V_1=t_1$. Gray denotes unresolved regions, and dots along $V_2=V_3$ mark (b)--(d). (f) Comparison of the trial free energies constructed from the complete eigenbases of (b) and (d). Red and blue indicate regions where the FCI and AHC trial free energies are lower, respectively. The black curve marks their equality. The inset shows both trial free energies relative to the exact free energy $F_c^{\mathrm{ED}}$ along the dashed line at $V_2=V_3=1.3t_1$. (g) Hall conductivity at the parameters of (c), with a dashed guide at $e^2/(3h)$. The inset shows the high-temperature decay of $\sigma_{xy}$.}
    \label{fig:honeycomb_sm}
\end{figure*}

We study spin-polarized fermions in a generalized Haldane model on the honeycomb lattice, with two sites, $A$ and $B$, per unit cell [Fig.~\ref{fig:honeycomb_sm}(a)]~\cite{HaldanePRL1988Model,ChenSB2026Fractional}. Both the hopping and the density--density repulsion extend through third neighbors. In the electron representation, the first- and third-neighbor hoppings are real, with $t_1>0$ and $t_3=-0.58t_1$. The second-neighbor hopping is $t_2=0.6t_1e^{i\phi_2}$ along the arrows in Fig.~\ref{fig:honeycomb_sm}(a) and $t_2^*$ in the reverse direction, with $\phi_2=0.4\pi$. This phase pattern breaks time-reversal symmetry while preserving zero net flux through the unit cell.

We perform ED in the hole representation, retaining both bands. Writing $h_i^\dagger=c_i$ and $n_i^h=h_i^\dagger h_i$, the Hamiltonian at fixed hole number becomes, up to an additive constant,
\begin{equation}
H=\sum_{\ell=1}^{3}\sum_{\langle ij\rangle_\ell}
\left[
  \left(\widetilde t_{ij}h_i^\dagger h_j+\mathrm{H.c.}\right)
  +V_\ell n_i^h n_j^h
\right],
\qquad
\widetilde t_{ij}=-t_{ij}^* .
\label{eq:honeycomb_hole_model}
\end{equation}
Each $\ell$th-neighbor bond is counted once. We fix $V_1=t_1$ and vary $V_2$ and $V_3$ independently. The $3\times3$ torus contains 18 sites and $N_h=3$ holes, corresponding to band filling $\nu=N_h/(N_xN_y)=1/3$. We label the many-body momentum by $K=N_yK_x+K_y$.

Figure~\ref{fig:honeycomb_sm}(e) shows the ground-state phase diagram. We identify the phases from the momenta of the lowest states at zero boundary twist and their total many-body Chern number $C$, evaluated on a $12\times12$ twist grid. We assign a phase when the corresponding manifold is separated from the next level at zero twist and carries the expected Chern number. Along $V_2=V_3\equiv V$, the three lowest states at $V=0.1t_1$ all lie in $K=0$ and form an FCI manifold with total $C=1$ [Fig.~\ref{fig:honeycomb_sm}(b)]. At $V=3t_1$, the ground-state doublet occupies $K=5,7$ and carries total $C=2$, consistent with an AHC [Fig.~\ref{fig:honeycomb_sm}(d)]. The corresponding manifold-averaged Hall conductivities are $e^2/(3h)$ and $e^2/h$, respectively. At the intermediate coupling $V=1.3t_1$, the two manifolds interleave [Fig.~\ref{fig:honeycomb_sm}(c)]. The ground state lies in $K=0$, while the $K=5,7$ doublet lies only $0.033t_1$ above it, below the second $K=0$ state at $0.167t_1$.

Following the variational approach introduced in the main text, we construct two trial free energies using the complete many-body eigenbases $\{|n_s\rangle\}$ of the FCI and AHC reference Hamiltonians in Figs.~\ref{fig:honeycomb_sm}(b) and (d), respectively. Keeping both reference eigenbases fixed, we evaluate the trial free energies for the Hamiltonian $H(V)$ along $V_2=V_3=V$,
\begin{equation}
F_s^{\mathrm{trial}}(T,V)
=-k_{\mathrm B}T\ln\sum_n
\exp\!\left[-\frac{\langle n_s|H(V)|n_s\rangle}
{k_{\mathrm B}T}\right],
\end{equation}
where $s=\mathrm{FCI},\mathrm{AHC}$. Both trial free energies provide upper bounds on the exact canonical free energy.

Figure~\ref{fig:honeycomb_sm}(f) shows which trial ensemble has the lower free energy in the $V$--$T$ plane. Upon heating, the region where the FCI trial free energy is lower extends toward stronger interactions. At $V=1.3t_1$, the AHC trial free energy is lower at zero temperature. The two estimates cross at $k_{\mathrm B}T_c/t_1\simeq0.18$, above which the FCI trial free energy becomes lower [inset of Fig.~\ref{fig:honeycomb_sm}(f)]. The more negative slope of the FCI branch at the crossing implies a larger entropy for the FCI trial ensemble. Although the crossing temperature depends on the choice of reference eigenbases, this variational comparison illustrates how entropy can favor the FCI trial ensemble upon heating.

Figure~\ref{fig:honeycomb_sm}(g) shows the Hall conductivity at $V=1.3t_1$, obtained from the full many-body Kubo sum on a $12\times12$ twist grid with broadening $\eta=0.01t_1$. At low temperature, $\sigma_{xy}$ is close to the FCI value of $e^2/(3h)$. Upon heating, it rises to a peak of approximately $0.57\,e^2/h$, consistent with the thermal population of the low-lying AHC doublet [Fig.~\ref{fig:honeycomb_sm}(c)]. This maximum occurs below the trial free-energy crossing temperature. As the temperature increases further, higher-energy states contribute and $\sigma_{xy}$ decreases. At high temperatures, the Boltzmann weights become equal and the population differences entering the Kubo sum vanish, as shown in the inset of Fig.~\ref{fig:honeycomb_sm}(g).

\begin{figure*}[t]
    \centering
    \includegraphics[width=0.5\textwidth]{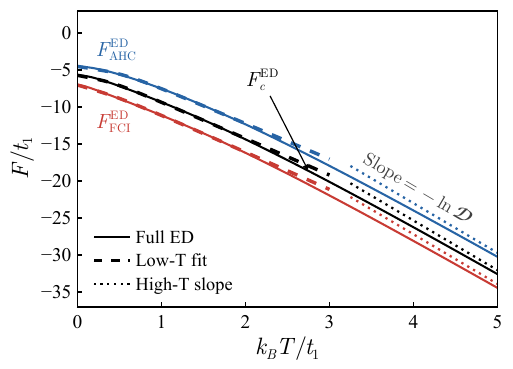}
    \caption{Canonical free energies of the honeycomb-lattice model at $V_2=V_3=0.1t_1$ (red), $1.3t_1$ (black), and $3t_1$ (blue), corresponding to Figs.~\ref{fig:honeycomb_sm}(b)--(d), respectively. The dashed curves are fitted over $0<k_{\mathrm B}T/t_1\leq 2$ and extrapolated to $k_{\mathrm B}T/t_1=3$, and dotted lines indicate the common high-temperature slope $-\ln\mathcal D$.}
    \label{fig:honeycomb_free_energy}
\end{figure*}

Figure~\ref{fig:honeycomb_free_energy} shows the exact canonical free energies of the three Hamiltonians in Figs.~\ref{fig:honeycomb_sm}(b)--(d), obtained from the complete many-body spectra. As in the triangular-lattice model, we fit the low-temperature free energies to the two-level approximation
\begin{equation}
F(T)\simeq E_0-k_{\mathrm B}T
\ln\left[g_0+g_1e^{-\Delta/(k_{\mathrm B}T)}\right],
\end{equation}
with $E_0$ fixed to the respective ED ground-state energy. Fitting over $0<k_{\mathrm B}T/t_1\leq2$ yields characteristic excitation energies $\Delta/t_1\simeq1.42$, $1.52$, and $2.14$ for $V/t_1=0.1$, $1.3$, and $3.0$, respectively. Here $g_0$ and $g_1$ represent effective spectral weights over the fitting interval and need not coincide with the microscopic degeneracies. At high temperatures, all three curves approach the same asymptotic slope $\mathrm{d}F/\mathrm{d}(k_{\mathrm B}T)\to-\ln\mathcal D$, where $\mathcal D=\binom{18}{3}=816$ is the Hilbert-space dimension.

\section{Continuum model for rhombohedral pentalayer graphene on hBN}
\label{sm:r5g-hbn}

We detail the continuum model used in our calculations. We first describe isolated rhombohedral pentalayer graphene (R5G) using the tight-binding model of Ref.~\cite{Uzan2025hBN}. We number the graphene layers from $\ell=1$, adjacent to the hBN substrate, to $\ell=5$. In the sublattice basis $(A_1,B_1,A_2,B_2,\ldots,A_5,B_5)$, the $10\times10$ Bloch Hamiltonian is
\begin{equation}
H_{\mathrm{R5G}}(\mathbf p)=
\begin{pmatrix}
h_1       & v         & w         & 0         & 0 \\
v^\dagger & h_2       & v         & w         & 0 \\
w^\dagger & v^\dagger & h_3       & v         & w \\
0         & w^\dagger & v^\dagger & h_4       & v \\
0         & 0         & w^\dagger & v^\dagger & h_5
\end{pmatrix}.
\label{eq:r5g_hamiltonian}
\end{equation}
Each entry is a $2\times2$ block. Following Ref.~\cite{Uzan2025hBN}, we define the graphene structure factor as a sum over the three nearest-neighbor bonds,
\begin{equation}
f(\mathbf p)=\sum_{n=0}^{2}e^{i\mathbf p\cdot\boldsymbol{\delta}_n},
\qquad
\boldsymbol{\delta}_n
=R_{2\pi n/3}
\begin{pmatrix}0\\ a/\sqrt{3}\end{pmatrix},
\label{eq:r5g_structure_factor}
\end{equation}
where $a$ is the graphene lattice constant and $R_\phi$ denotes a counterclockwise rotation by $\phi$. Writing $f=f(\mathbf p)$, the intralayer, adjacent-layer, and next-nearest-layer blocks are
\begin{align}
h_\ell(\mathbf p)
&=U_\ell I_2+
\begin{pmatrix}
\delta_1(1-\delta_{\ell,1}) & -t_0 f \\
-t_0 f^* & \delta_1(1-\delta_{\ell,5})
\end{pmatrix}, \\
v(\mathbf p)
&=\begin{pmatrix}
-t_4 f & -t_3 f^* \\
t_1    & -t_4 f
\end{pmatrix},
\qquad
w=\begin{pmatrix}
0 & t_2/2 \\
0 & 0
\end{pmatrix}.
\end{align}
The vertical hopping $t_1$ connects $B_\ell$ to $A_{\ell+1}$, leaving $A_1$ and $B_5$ as the two outer non-dimer sites. The onsite offset $\delta_1$ shifts the dimer sites relative to these two orbitals. The layer potentials are
\begin{equation}
(U_1,U_2,U_3,U_4,U_5)
=D\left(1,\tfrac12,0,-\tfrac12,-1\right)
+\delta_2(1,-1,-1,-1,1).
\label{eq:r5g_layer_potentials}
\end{equation}
Here $\delta_2$ sets the potential offset between the outer and inner layers. The displacement-field parameter $D$ quoted in the main text is the energy bias $D=(U_1-U_5)/2$.

We next couple layer~1 to hBN. For a relative twist angle $\theta$ and hBN lattice constant $a_{\mathrm{hBN}}$, the moir\'e reciprocal vectors are
\begin{equation}
\mathbf G_i^{\mathrm M}
=\left(I_2-\frac{a}{a_{\mathrm{hBN}}}R_\theta\right)\mathbf b_i,
\qquad i=1,2,
\end{equation}
where $\mathbf b_1=(2\pi/a)(1,-1/\sqrt{3})$ and $\mathbf b_2=(2\pi/a)(0,2/\sqrt{3})$ are the graphene reciprocal vectors. We write $G_{\mathrm M}=|\mathbf G_1^{\mathrm M}|$ and $a_{\mathrm M}=4\pi/(\sqrt{3}G_{\mathrm M})$. For a momentum $\mathbf k$ in the moir\'e Brillouin zone, a plane wave indexed by $\mathbf G=m\mathbf G_1^{\mathrm M}+n\mathbf G_2^{\mathrm M}$ samples the graphene Hamiltonian at
\begin{equation}
\mathbf p_{\mathbf G}=\mathbf K_\tau+\mathbf k+\mathbf G,
\qquad
\mathbf K_\tau=\tau\left(\frac{4\pi}{3a},0\right),
\end{equation}
where $\tau=\pm1$ labels the two valleys. We evaluate the full structure factor in Eq.~\ref{eq:r5g_structure_factor} at each $\mathbf p_{\mathbf G}$.

The alignment index $\xi$ specifies which hBN atoms lie beneath $(A_1,B_1)$ in a locally AA-stacked region. Their order is $(\mathrm B,\mathrm N)$ for $\xi=0$ and $(\mathrm N,\mathrm B)$ for $\xi=1$. With $S_\xi=\sigma_x^\xi$, the substrate Hamiltonian is
\begin{equation}
h_{\mathrm{hBN}}^{(\xi)}
=S_\xi\,\mathrm{diag}(V_{\mathrm B},V_{\mathrm N})\,S_\xi^\dagger .
\end{equation}
We retain both hBN orbitals explicitly. For each spin and valley, the continuum Hamiltonian in the plane-wave basis is
\begin{equation}
\bigl[H_{\tau}^{(\xi)}(\mathbf k)\bigr]_{\mathbf G',\mathbf G}
=
\begin{pmatrix}
h_{\mathrm{hBN}}^{(\xi)}\delta_{\mathbf G',\mathbf G}
&
W_{\mathbf G',\mathbf G}
\\
W_{\mathbf G,\mathbf G'}^\dagger
&
H_{\mathrm{R5G}}(\mathbf p_{\mathbf G})\delta_{\mathbf G',\mathbf G}
\end{pmatrix}.
\label{eq:r5g_hbn_continuum}
\end{equation}
The tunneling block couples hBN only to the adjacent graphene layer. With $P_1=(I_2,0,0,0,0)$ selecting $(A_1,B_1)$, its three Fourier components are
\begin{align}
W_{\mathbf G',\mathbf G}
&=\sum_{j=0}^{2}T_j^{(\tau,\xi)}P_1\,
  \delta_{\mathbf G'-\mathbf G,\,\tau\mathbf Q_j}, \\
(\mathbf Q_0,\mathbf Q_1,\mathbf Q_2)
&=(\mathbf 0,-\mathbf G_1^{\mathrm M},
          -\mathbf G_1^{\mathrm M}-\mathbf G_2^{\mathrm M}).
\end{align}
Here $\mathbf G'-\mathbf G$ is the momentum transferred from graphene to hBN. The tunneling matrices are
\begin{equation}
T_j^{(\tau,\xi)}
=S_\xi
\begin{pmatrix}
t_{\mathrm{BC}} & 0 \\
0 & t_{\mathrm{NC}}
\end{pmatrix}
S_\xi^\dagger
\begin{pmatrix}
\kappa_{\mathrm{hBN}} & \omega^{\tau j} \\
\omega^{-\tau j} & \kappa_{\mathrm{hBN}}
\end{pmatrix},
\qquad
\omega=e^{-2\pi i/3}.
\end{equation}
The ratio $r_{\mathrm{NB}}=t_{\mathrm{NC}}/t_{\mathrm{BC}}$ distinguishes nitrogen--carbon from boron--carbon tunneling. The factor $\kappa_{\mathrm{hBN}}$ accounts for the suppression of AA tunneling by lattice relaxation. The two valleys are related by time reversal, and the Hamiltonian is spin independent.

Table~\ref{tab:r5g_hbn_parameters} gives the parameters used in this work. We diagonalize Eq.~\ref{eq:r5g_hbn_continuum} with a circular plane-wave cutoff $|\mathbf G|\leq G_{\mathrm{cut}}$. The cutoff in the table retains 37 plane waves, giving a $444\times444$ Hamiltonian at each $\mathbf k$ for one spin and valley.

We perform self-consistent HF calculations at $\nu=1$ within the four lowest conduction bands of a single spin and valley, using a $12\times12$ momentum grid. We retain both Hartree and Fock contributions and use the interaction defined in Eq.~\ref{eq:interaction} of the main text, with $\kappa=4$. Momentum transfers are restricted to $0<|\bm q|\leq 2G_M$, with the uniform contribution removed by the neutralizing background. We subsequently project the microscopic Hamiltonian onto the lowest HF conduction band and perform ED with $N_e=12$ electrons on a $6\times3$ torus at $\nu=2/3$. The projected one-body dispersion is obtained from the expectation value of the bare Hamiltonian in the HF orbitals, thereby avoiding double counting of the HF self-energy.

\begin{table*}[t]
\centering
\caption{Parameters of the non-interacting R5G/hBN continuum model.
The upper block follows Extended Data Table~2 of Ref.~\cite{Uzan2025hBN}.
The lower block gives the substrate onsite energies, bias, geometry, valley,
and plane-wave cutoff used in this work. Energies are in meV.}
\label{tab:r5g_hbn_parameters}
\renewcommand{\arraystretch}{1.2}
\begin{tabular}{|*{10}{c|}}
\hline
$t_0$ & $t_1$ & $t_2$ & $t_3$ & $t_4$
& $\delta_1$ & $\delta_2$ & $t_{\mathrm{BC}}$
& $r_{\mathrm{NB}}$ & $\kappa_{\mathrm{hBN}}$ \\
\hline
$3100$ & $380$ & $-15$ & $-290$ & $-141$
& $10.5$ & $2$ & $144$ & $0.5$ & $0.5$ \\
\hline\hline
$V_{\mathrm B}$ & $V_{\mathrm N}$ & $D$
& $a$ (\AA) & $a_{\mathrm{hBN}}$ (\AA) & $\theta$
& $\xi$ & $\tau$ & $a_{\mathrm M}$ (nm) & $G_{\mathrm{cut}}/G_{\mathrm M}$ \\
\hline
$3340$ & $-1400$ & $-92$ & $2.460$ & $2.504$ & $0.70^\circ$
& $1$ & $+1$ & $11.53$ & $3$ \\
\hline
\end{tabular}
\end{table*}





\end{document}